%% file: colour_flow_nature.tex
\documentclass[reprint,preprintnumbers,nofootinbib,superscriptaddress,amsmath,amssymb,aps,prd]{revtex4-2}
\pdfoutput=1
\usepackage{graphicx,hyperref,braket,orcidlink,algorithm2e,amssymb,amsmath,dsfont,subfigure,lineno,bm,slashed,multirow}
\usepackage{booktabs,xspace,tikz,quantikz}
\usetikzlibrary{arrows.meta,positioning,fit,calc,decorations.pathreplacing}
\usepackage[nolist,nohyperlinks]{acronym}
\graphicspath{{figs/}}
\hypersetup{
    bookmarks=true,
    unicode=true,
    pdftoolbar=true,
    pdfmenubar=true,
    pdffitwindow=false,
    pdfstartview={FitH},
    pdftitle={Full-colour parton showers on a quantum computer},
    pdfauthor={J.Y. Araz, R.D.P. East, J.R. Forshaw, M. Grandadam, R. Jenkinson, M. Koch-Janusz},
    pdfsubject={Parton showers on quantum hardware},
    pdfcreator={J.Y.~Araz},
    pdfproducer={},
    pdfkeywords={parton shower, quantum chromodynamics, colour coherence, quantum simulation, open quantum systems},
    pdfnewwindow=true,
    colorlinks=true,
    linkcolor=blue,
    citecolor=olive,
    filecolor=magenta,
    urlcolor=cyan
}

\definecolor{org}{HTML}{FF4F00}

\newcommand{\qqbar}{q\bar{q}}
\newcommand{\dt}{\Delta t}
\newcommand{\CF}{C_F}
\newcommand{\threebar}{\bar{\mathbf 3}}
\newcommand{\sixbar}{\overline{\mathbf 6}}

\begin{document}

\title{Full-colour parton showers on a quantum computer}

\author{Jack Y. Araz\orcidlink{0000-0001-8721-8042}}
\email{j.araz@ucl.ac.uk}
\affiliation{Department of Physics and Astronomy, University College London, London, WC1E 6BT, UK}
\affiliation{Department of Engineering, City St.\ George's, University of London, London, EC1V 0HB, UK}
\author{Richard D.\ P.\ East\orcidlink{0000-0002-5818-483X}}
\email{rdp.east@gmail.com}
\affiliation{Haiqu, Inc., Newlab, 19 Morris Avenue, Brooklyn, NY 11205, USA}
\author{Jeffrey R.\ Forshaw\orcidlink{0000-0001-9590-7390}}
\email{jeffrey.forshaw@manchester.ac.uk}
\affiliation{Department of Physics and Astronomy, University of Manchester, Manchester, UK}
\author{Maxence Grandadam}
\email{maxence@haiqu.ai}
\affiliation{Haiqu, Inc., Newlab, 19 Morris Avenue, Brooklyn, NY 11205, USA}
\author{Ross Jenkinson\orcidlink{0000-0003-3199-6704}}
\email{ross.jenkinson@manchester.ac.uk}
\affiliation{Department of Physics and Astronomy, University of Manchester, Manchester, UK}
\author{Maciej Koch-Janusz}
\email{maciej@haiqu.ai}
\affiliation{Haiqu, Inc., Newlab, 19 Morris Avenue, Brooklyn, NY 11205, USA}

\begin{abstract}
In high-energy particle collisions, quarks and gluons (partons) radiate soft gluons coherently, with quantum interference governed by their joint colour state. The colour space grows exponentially with the number of gluons, and standard parton showers cannot fully capture the interference beyond the leading-colour approximation. Here we present a hybrid parton shower in which a classical processor samples momenta and a quantum processor evolves the full colour state. A single unitary interaction generates both gluon emission and the evolution of the colour state in the absence of emission. Measuring one qubit after each emission attempt yields a shower history of unit weight. The colour symmetry of the strong interaction reduces each attempt to one rotation per radiating colour line. Both the number of qubits and the gate count per attempt grow linearly with the number of partons. On the IBM Phoenix quantum computer, we reproduce the string effect and observe colour correlations developing between initially uncorrelated partons when no gluon is emitted, an effect that vanishes at leading colour. These are the first full-colour parton shower simulations on quantum hardware.
\end{abstract}

\maketitle

\acrodef{QCD}{quantum chromodynamics}
\acrodef{LHC}{Large Hadron Collider}
\acrodef{QPU}{quantum processing unit}

The interpretation of measurements at the \ac{LHC} relies on accurate simulations of high-energy particle collisions. While the underlying short-distance (hard) scattering typically produces only a few energetic partons, the experimentally observed final state can contain hundreds of particles. The evolution from the hard scattering to the observed final state is largely governed by \ac{QCD}, through successive emissions of additional partons and their subsequent hadronisation. Parton shower algorithms simulate this radiation by exploiting the enhanced probability of emissions that are soft (low in energy), collinear (small relative angles), or both~\cite{Buckley:2011ms}. Achieving precision in collider simulations therefore requires a description of \ac{QCD} radiation, including its quantum-mechanical interference effects.

Quarks and gluons carry colour, the charge of the strong interaction. A quark has $N_c=3$ independent colour states and a gluon $N_c^2-1=8$. The amplitude for emitting a soft gluon is a coherent sum over all possible emitters, making the radiation pattern sensitive to their joint, generally entangled, colour state. One consequence of this is colour coherence, which says that a soft gluon emitted at a large angle to a narrow spray of partons couples to their total colour charge~\cite{Bassetto1983}. Another is the suppression of radiation between the quark and antiquark in $e^+e^-\to q\bar{q}g$ events, known as the string effect~\cite{Azimov:1985,JADE:1981}.

Colour coherence can be built into probabilistic branching algorithms~\cite{Marchesini:1983bm,GustafsonPettersson1988} and is an essential feature of current simulations~\cite{Bewick:Herwig73,Bierlich:2022pfr,Bothmann:Sherpa3,vanBeekveld:2023ivn}. However, these approaches are ultimately unable to account in full for soft-gluon interference effects beyond the leading-colour approximation ($N_c\to\infty$). For example, it is known that the full-colour summation of non-global logarithms~\cite{Dasgupta:2001sh} requires colour correlations between arbitrarily many wide-angle gluons. Also, in hadron collisions, Coulomb gluon exchange can lead to a breakdown of colour coherence and the appearance of super-leading logarithms~\cite{Forshaw:2006fk}.

A systematic treatment of colour interference effects is possible using algorithms that sample parton momenta classically and evolve colour amplitudes or density
matrices~\cite{Nagy:2019pjp,DeAngelis:2020rvq}. The calculations are challenging on classical hardware because the colour basis required to specify a general $n$-gluon state grows exponentially with $n$. Importantly, the same state can be encoded in only $\mathcal{O}(n)$ qubits. Our goal is therefore to realise the evolution of this state on a quantum processor.

A key feature of the evolution is that even the absence of radiation can change the colour state. In conventional parton showers, the probability of no emission between two evolution scales is given by a Sudakov factor. In full colour, virtual corrections instead give rise to a Sudakov operator acting on the colour state~\cite{AngelesMartinez:2018cfz}. This operator preferentially suppresses components of the state that radiate more strongly, thereby modifying the pattern of subsequent radiation. The resulting evolution is non-unitary and cannot be implemented directly using only unitary quantum gates acting on the colour register. Existing quantum algorithms for parton showers have addressed interference between intermediate fermion states~\cite{Bauer:2019qxa,Bauer:2023ujy}, collinear
splittings~\cite{Bepari:2020xqi,Bepari:2021kwv} and leading-colour dipole cascades~\cite{Gustafson:2022dsq}. Related work has demonstrated the quantum simulation of colour factors and interference between Feynman diagrams~\cite{Chawdhry:2023jks,Chawdhry:2025wil}, and the evolution of quarks and gluons in a medium~\cite{Barata:2023clv,Qian:2024gph,Castro:2025jet}. None of these approaches combines successive soft-gluon emissions with full-colour Sudakov evolution.

In the remainder of this paper, we realise this evolution on quantum hardware by enlarging the register. Although gluon emission and Sudakov evolution without emission are individually non-unitary, together they conserve probability: coupling the colour register to an empty candidate-gluon register and a flag qubit generates both branches (emission and non-emission) through a single unitary interaction. Measuring the flag mid-circuit after each emission attempt projects onto either an emitted gluon or the Sudakov-evolved colour state, so the sequence of flag outcomes directly determines the simulated event. Each quark carries one colour line and each gluon two, with every line encoded as a qutrit in a pair of qubits. The circuit design exploits the colour symmetry of \ac{QCD}, which fixes the interaction of each colour line with the candidate gluon up to a single rotation between ``no emission'' and ``emission'' whose angle carries the entire kinematic dependence. Our experiments on the IBM Phoenix quantum device reproduce three signatures of coherent colour evolution: the string effect, a nearly threefold difference in emission rates for the same four partons prepared in two different colour states, and, uniquely beyond leading colour, the growth of colour correlations between initially uncorrelated partons in the absence of emission.

\section{Soft-gluon evolution as an open quantum system}
\label{sec:evolution}

We work in the soft-gluon approximation, since it is the coherent emission of soft gluons that gives rise to the colour interference effects described above. Specifically, we adopt the amplitude-level formulation of soft-gluon evolution on which the classical code \textsc{CVolver} is built~\cite{AngelesMartinez:2018cfz, DeAngelis:2020rvq}. We consider a quark and an antiquark created in a colour singlet, as in the decay of a $Z$ boson, together with the soft gluons emitted subsequently. In the soft limit, the emitters do not recoil, so their directions remain fixed and only the colour state $|\psi_n\rangle$ of the $n$-gluon configuration evolves. The emission of a gluon with direction $\hat k$ and polarisation $\lambda$, collectively denoted $\xi = (\hat k, \lambda)$, is represented by the current
\begin{equation}
  J_n(\xi)\,|\psi_n\rangle = \sum_{i=1}^{n+2}\sum_{a=1}^{8} c_i(\xi)\, \mathbf T_i^a |\psi_n\rangle \otimes |a\rangle ,
  \label{eq:current}
\end{equation}
where $\mathbf T_i^a$ is the colour generator of particle $i$, $|a\rangle$ the colour of the new gluon and $c_i(\xi)$ the eikonal factor associated with particle $i$ (\hyperref[app:evolution]{App.}~\ref{app:evolution}). Kinematics enters only through the numbers $c_i$ and colour only through the operators $\mathbf T_i^a$.

Gluons are emitted in order of decreasing energy $E$, and the evolution variable $t=(\alpha_s/\pi)\ln(Q/E)$ plays the role of time, where $\alpha_s$ is the strong coupling and $Q$ is the energy of the hard process. The colour density matrix $\rho_n$ of the $n$-gluon state, whose trace is the probability of $n$ gluons, obeys~\cite{AngelesMartinez:2018cfz}
\begin{align}
  \frac{\mathrm d\rho_n}{\mathrm dt} &= \int\!\mathrm d\mu(\xi)\, J_{n-1}(\xi)\,\rho_{n-1}\,J^\dagger_{n-1}(\xi) - G_n\rho_n - \rho_n G_n , \label{eq:master}\\
  G_n &= \frac12\int\!\mathrm d\mu(\xi)\, J_n^\dagger(\xi) J_n(\xi) , \label{eq:sudakovG}
\end{align}
where $\int\mathrm d\mu(\xi)$ denotes integration over the directions and summation over the polarisations of the emitted gluon. The first term of Eq.~\eqref{eq:master} describes the emission of a gluon, whereas the remaining terms describe the evolution between emissions, during which the colour state is multiplied by the Sudakov operator $e^{-G_n t}$. This operator reduces the norm of the state and, since $G_n$ is a matrix in colour space, it also rotates the state by depleting strongly radiating colour configurations relative to weakly radiating ones. Equation~\eqref{eq:master} has the form of a Lindblad master equation~\cite{Lindblad:1976gen, Gorini:1976cp} with jump operators $J_n(\xi)$, and a single shower constitutes one of its quantum trajectories~\cite{Dalibard:1992}. In the leading-colour approximation, $G_n$ is diagonal in the basis of colour flows, in which every colour line is connected to an anticolour line and each connected pair radiates as an independent dipole, whereas for three colours the off-diagonal elements of $G_n$ mix the flows.

The colour-singlet space of a quark, an antiquark and $n$ gluons has dimension 1, 1, 3 and 10 for $n=0$, 1, 2 and 3. 
With at most one gluon, there is a single colour state, and colour enters the radiation only through constant colour factors, one for each pair of emitters. With two gluons, the same four particles can be in different colour states, which emit a third gluon at different rates, and the Sudakov operator changes the colour state in the absence of emission.

\begin{figure*}[htbp]
  \centering
  \includegraphics[width=\textwidth]{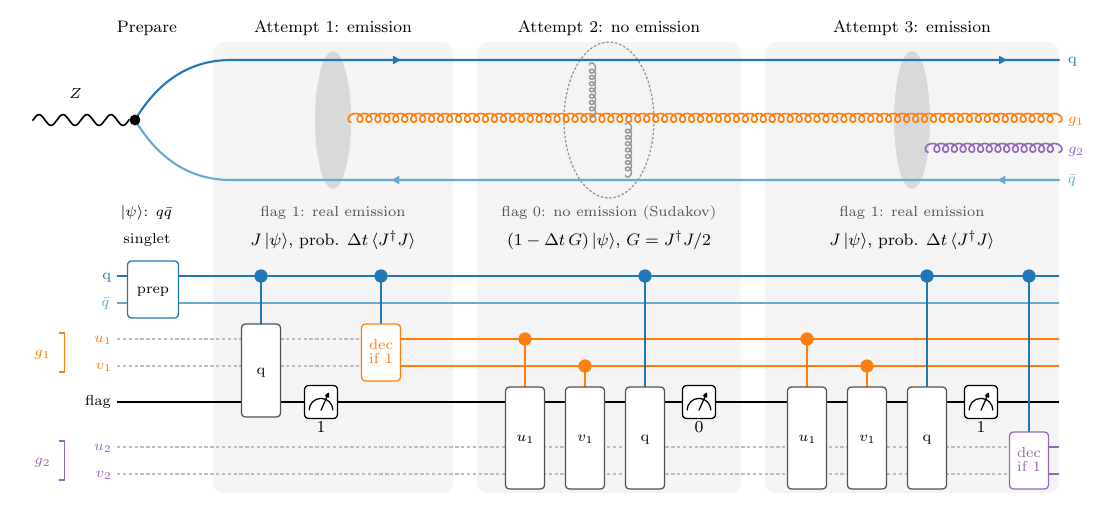}
  \caption{\textbf{Schematic representation of a shower history and the corresponding circuit diagram.}
  A quark--antiquark pair produced in a colour singlet evolves through three attempts with flag outcomes 1 (emission), 0 (no emission) and 1.
  \emph{Top:} corresponding parton configuration, with emission of the gluons $g_1$ and $g_2$ in the first and third attempts and, in the second attempt, only the virtual (Sudakov) correction, represented by a dashed loop.
  \emph{Middle:} operation applied to the colour state $|\psi\rangle$ in each attempt, namely the jump operator $J$ for flag outcome 1, occurring with probability $\dt\,\langle J^\dagger J\rangle$ to first order in $\dt$, and the no-emission operator $1-\dt\,G$, with $G=J^\dagger J/2$, for flag outcome 0.
  \emph{Bottom:} circuit diagram, where each wire represents one colour line encoded in a qutrit: the quark $q$, the antiquark $\bar q$, and the colour and anticolour lines $u_k$ and $v_k$ of gluon $g_k$, drawn dashed before emission. Following the preparation of the $ q \bar q$ singlet, each attempt consists of one block per radiating colour line and a measurement of the flag. A dot marks the radiating line on which a block acts jointly with the empty candidate gluon and the flag, and does not denote a control. The decoder (``dec if 1''), acting on the lines of the new gluon and on the last line of the sweep, is applied only for flag outcome 1. The antiquark line is removed from every sweep by a common shift of the emission weights. In the experiments, the most recently emitted gluon is removed instead once one is present (\hyperref[app:fixedweight]{App.}~\ref{app:fixedweight}).}   
  \label{fig:history}
\end{figure*}

\section{The quantum algorithm}
\label{sec:algorithm}

\subsection{Unitary dilation of an emission attempt}
\label{sec:step}
Although neither term of Eq.~\eqref{eq:master} is unitary, their combination conserves probability and can therefore be generated by a single unitary acting on an enlarged system. For a candidate gluon, whose direction and polarisation $\xi$ have been drawn classically, and a step $\dt$, we introduce a flag qubit $f$ prepared in $|0\rangle$ and apply
\begin{equation}
  U = \exp\!\Big[-i\sqrt{\dt}\,\big(J\otimes|1\rangle\langle0|_f + \mathrm{h.c.}\big)\Big] ,
  \label{eq:dilation}
\end{equation}
whose action is
\begin{equation}
  U|\psi\rangle|0\rangle_f = (1-\dt\,G)|\psi\rangle|0\rangle_f - i\sqrt{\dt}J|\psi\rangle|1\rangle_f + \mathcal O(\dt^{3/2}) ,
  \label{eq:branches}
\end{equation}
where we have dropped the index $n$ and the argument $\xi$, and $G = \tfrac12 J^\dagger J$ is the integrand of Eq.~\eqref{eq:sudakovG} for this candidate. The flag is measured at the end of the step, and we call one application of $U$ together with this measurement an \emph{emission attempt} (Fig.~\ref{fig:history}).
Outcome 1 leaves the register in $J|\psi\rangle$, corresponding to one additional gluon, and outcome 0 leaves the existing particles in their Sudakov-evolved state. Since the virtual correction is generated at second order by the same interaction as the emission, it requires no separate implementation. Because $U$ is unitary, the probabilities of the two outcomes sum to one for any step size, and not only to the order shown in Eq.~\eqref{eq:branches} (\hyperref[app:accuracy]{App.}~\ref{app:accuracy}). In repeated-interaction schemes for Lindblad dynamics~\cite{Cattaneo:2021, Pocrnic:2023, Ding:2023}, the ancilla is discarded after each step; here the flag is measured and, as in earlier quantum showers~\cite{Bauer:2019qxa, Deliyannis:2022uyo}, its measurement record constitutes the result (Fig.~\ref{fig:history}).

A shower is generated as a sequence of attempts, each shared between a classical and a quantum processor. The classical processor first draws the direction and polarisation $\xi$ of a candidate gluon from a proposal density $g(\xi)$ and evaluates the weights $c_i(\xi)/\sqrt{g(\xi)}$. The current $J$ is built with these weights in place of the eikonal factors $c_i(\xi)$, so that, averaged over proposals, the two outcomes reproduce Eq.~\eqref{eq:master} to first order in $\dt$ for any proposal density (\hyperref[app:accuracy]{App.}~\ref{app:accuracy}). The quantum processor then applies $U$ and returns the flag. If a gluon is emitted, it joins the classical event record and acts as a source in all subsequent attempts. Since the momenta are held classically and the colour register is not read out during a shower, each record of flags occurs with the probability of the shower history it describes, given by the squared norm of the colour state built up from the corresponding branches of Eq.~\eqref{eq:branches}. Each shower is therefore a unit-weight event that includes all interference between colour structures.

\subsection{Symmetry-adapted decomposition of the emission step}
\label{sec:symmetry}

The unitary $U$ of Eq.~\eqref{eq:dilation} must still be expressed in terms of gates. In this section we describe how colour is stored in the register, how $U$ separates into one operation for each colour line, and how the colour symmetry of \ac{QCD} reduces each of these operations to a single rotation, which leads to the circuit shown in Fig.~\ref{fig:circuit}.

The colour register stores each colour line in a qutrit whose basis states $|x\rangle$ are the three possible colours (we call this the \emph{colour basis}). A quark or an antiquark occupies one qutrit and a gluon a pair of qutrits, representing its colour and anticolour lines and drawn as the wires $u_k$ and $v_k$ in Fig.~\ref{fig:history}. Of the nine states of such a pair, eight form the colour octet and represent a gluon, and the ninth, the colour singlet $|\Omega\rangle$, represents an empty register ($\mathbf 3\otimes\threebar=\mathbf 1\oplus\mathbf 8$). Each attempt acts on one empty pair, the \emph{candidate}, which is drawn as a dashed line in Fig.~\ref{fig:history} until it receives a gluon. An emission moves the candidate from the singlet into the octet, so that the occurrence of an emission can be recorded without measuring the colour of the gluon.

The colour charge of a gluon is the sum of the charges of its two lines, so the current is a sum over the existing colour lines, $J=\sum_\ell A_\ell$. Here $A_\ell=w_\ell\sum_a\mathbf T^a_\ell\otimes|a\rangle\langle\Omega|$ describes the emission of a gluon of colour $a$ from line $\ell$ into the empty candidate; $\mathbf T^a_\ell$ is the colour generator of the line, and the weight is $w_\ell=c_i/\sqrt g$, where $i$ is the particle that carries the line. Rather than exponentiating the whole sum, as in Eq.~\eqref{eq:dilation}, we exponentiate its terms one after another. We call the unitary $E_\ell$ given by Eq.~\eqref{eq:dilation} with $J$ replaced by $A_\ell$ a \emph{block}, and the ordered product of the blocks in one attempt a \emph{sweep}, so that each attempt in Fig.~\ref{fig:history} consists of one sweep followed by the measurement of the flag. Acting on an empty candidate, the sweep reproduces Eq.~\eqref{eq:branches} to the order shown there (\hyperref[app:accuracy]{App.}~\ref{app:accuracy}). Since a singlet carries no net colour charge, a common shift of all weights leaves $J|\psi\rangle$ unchanged, which we use to give one particle zero weight and thereby remove it from each sweep (\hyperref[app:fixedweight]{App.}~\ref{app:fixedweight}); the $L$ lines that remain are referred to as radiating.

The form of each block is fixed by colour symmetry. Consider a colour line in colour state $|x\rangle$ together with an empty candidate, $|x,\Omega\rangle$ (an anticolour line is treated in the same way). Acting on this state, $A_\ell$ produces $w_\ell\sum_a \mathbf T^a|x\rangle\otimes|a\rangle$, in which the line has emitted a gluon into the candidate. Because $\sum_a\mathbf T^a\mathbf T^a$ is $\CF=4/3$ times the identity, this is $w_\ell\sqrt{\CF}$ times a normalised state $|b_x\rangle$, with the same factor for every colour $x$. Conversely, $A_\ell^\dagger$ returns $|b_x\rangle$ to $w_\ell\sqrt{\CF}\,|x,\Omega\rangle$ and gives zero on every state orthogonal to the three $|b_x\rangle$. The block therefore connects each state $|x,\Omega\rangle|0\rangle_f$ only to its partner $|b_x\rangle|1\rangle_f$, and leaves all other states unchanged:
\begin{align}
  E_\ell\,|x,\Omega\rangle|0\rangle_f &= \cos\theta_\ell\,|x,\Omega\rangle|0\rangle_f - i\sin\theta_\ell\,|b_x\rangle|1\rangle_f , \label{eq:rotation}\\
  \theta_\ell &= \sqrt{\dt}\,w_\ell\sqrt{\CF} . \label{eq:angle}
\end{align}
Each block thus reduces to a single rotation, whose angle carries the entire momentum dependence. The group-theoretical origin of this result, an instance of Schur's lemma, is described in \hyperref[app:gates]{App.}~\ref{app:gates}.

Figure~\ref{fig:circuit} shows how a sweep is assembled from gates, for an attempt with two radiating lines. Because $|b_x\rangle$ is an entangled state of the line and the candidate, the rotation of Eq.~\eqref{eq:rotation} is not a simple gate in the colour basis. We therefore change to a basis in which it is simple, perform the rotation, and change back. The change of basis has two parts. The first, $D$, acts on the candidate alone and takes it from the colour basis to a basis of nine labels $|p,z\rangle$, with $p,z\in\{0,1,2\}$, which we call the \emph{label basis}: the empty candidate $|\Omega\rangle$ becomes the label $|0,0\rangle$, and a gluon occupies the other eight. The second, $V_\sigma$, acts on the line and the candidate together, where $\sigma$ denotes the type of the line. It leaves $|x\rangle|0,0\rangle$ unchanged and takes $|b_x\rangle$, in which the candidate is in a superposition of the other eight labels, to $\eta_\sigma|x\rangle|1,0\rangle$, with $\eta_\sigma=1$ for a colour line and $-1$ for an anticolour line. The line then has the same colour $x$ whether or not it has emitted, and the candidate alone records the emission, in the single label $|1,0\rangle$.  The rotation $R_f$ therefore involves only the candidate and the flag and is the same gate whatever the colour of the line. With $\phi=\eta_\sigma\theta_\ell$, it takes $|0,0\rangle|0\rangle_f$ to $\cos\phi\,|0,0\rangle|0\rangle_f-i\sin\phi\,|1,0\rangle|1\rangle_f$ and $|1,0\rangle|1\rangle_f$ to $\cos\phi\,|1,0\rangle|1\rangle_f-i\sin\phi\,|0,0\rangle|0\rangle_f$, which is Eq.~\eqref{eq:rotation} in the label basis, and it leaves all other states unchanged. In terms of these gates, the block is $E_\ell=D^\dagger V_\sigma^\dagger R_f(\eta_\sigma\theta_\ell)\,V_\sigma D$.

Since all the blocks of a sweep share the one candidate, $D$ is not repeated for each block: the candidate is kept in the label basis throughout the sweep, which shortens the circuit. It enters the label basis at no cost, because the empty candidate is simply prepared as the label $|0,0\rangle$. When the sweep is complete, two transformations remain to be undone, that of the last line and that of the candidate. Neither acts on the flag, so both can be postponed until the flag has been measured. If the flag reads 0, nothing needs to be done, because the candidate is still empty and holds the label $|0,0\rangle$ with which the next attempt begins. If it reads 1, the two transformations are applied. We call them the \emph{decoder}, since they return the new gluon to the colour basis, in which its two lines radiate in subsequent attempts. The transformations are given explicitly in \hyperref[app:gates]{App.}~\ref{app:gates}.

\input{figs/fig2_block_circuit.tex}

With each qutrit encoded in two qubits, a shower of up to $N$ gluons requires $4N+5$ qubits, and an attempt with $n\ge1$ gluons present requires $120n+3$ two-qubit gates on a fully connected device (\hyperref[app:compilation]{App.}~\ref{app:compilation}), so the gate count of a shower with a fixed number of attempts per emission grows quadratically with $N$, whereas the dimension of the colour space grows exponentially.

\section{Experiments on a quantum processor}
\label{sec:experiments}

The experiments use two modes of the algorithm, which we call the \emph{kinematic shower} and the \emph{fixed-weight shower}. In the kinematic shower, the algorithm runs as described in Sec.~\ref{sec:algorithm}, with sampled directions and eikonal weights, and yields both the multiplicity and the angular distribution of the gluons. In the fixed-weight shower, each particle carries a constant weight, assigned at its creation, in place of its eikonal factor, so that colour is the only variable (\hyperref[app:fixedweight]{App.}~\ref{app:fixedweight}). We report two experiments on the IBM Phoenix processor (\hyperref[app:device]{App.}~\ref{app:device}), with circuits of 434 to 1,032 two-qubit gates. Experiment 1 uses the kinematic shower to test the string effect (Sec.~\ref{sec:stringeffect}). Experiment 2 uses the fixed-weight shower, and its circuits yield both the emission rates of Sec.~\ref{sec:rates} and, from the runs without emission, the colour correlators of Sec.~\ref{sec:mixing}.
All runs use $\dt=0.1$, for which the emission probability per attempt reaches 0.67.  
Device noise suppresses true emissions and generates spurious flags, so that a measured probability, such as the fraction $R$ of shots with an emission, differs from its noiseless value $x$. We assume that the two are related by a straight line, $R=a+s\,x$, as is the case if a circuit either executes correctly or fails and returns a result independent of $x$; the slope $s$ then represents the suppression of the signal and the offset $a$ the spurious contribution. To determine $a$ and $s$, we run reference circuits whose noiseless values are computed classically, in the manner of Clifford data regression~\cite{Czarnik:2021cdr, Lowe:2021}. They differ from the circuits of interest only in the angles of their single-qubit rotations, so they contain the same two-qubit gates, timing and measurements. The line is fitted to their measured values as a function of their noiseless values, and a value $R$ measured on a circuit of interest is then mitigated as $(R-a)/s$, without reference to its own noiseless value. A separate line is fitted for each measured quantity at each attempt and is shared by all angular regions or colour states compared within a figure, so that they are mitigated alike (\hyperref[app:mitigation]{App.}~\ref{app:mitigation}). Every measurement is compared with full colour, given by the noiseless output of the same circuits (\hyperref[app:continuum]{App.}~\ref{app:continuum}), and with leading colour, computed from the same initial state with each attempt replaced by its leading-colour limit, in which colour-connected dipoles radiate independently with colour factor $\CF$ for a quark--antiquark dipole and $C_A/2$ for a dipole containing a gluon, where $C_A=N_c=3$.

\subsection{Angular distribution of the second gluon}
\label{sec:stringeffect}

\begin{figure}[htbp]
  \centering
  \subfigure[Gluon multiplicity $P(n,t)$ as a function of the shower time $t$.]{\includegraphics[width=0.9\linewidth]{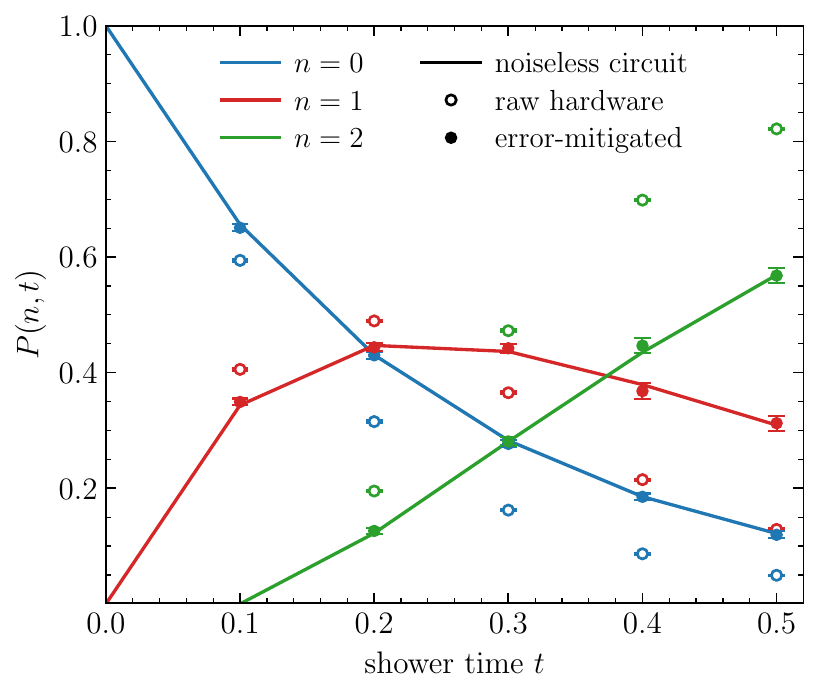}\label{fig:kinematic:a}}
  \hfill
  \subfigure[Share of second gluons per angular region of the event plane at $t=0.5$.]{\includegraphics[width=0.9\linewidth]{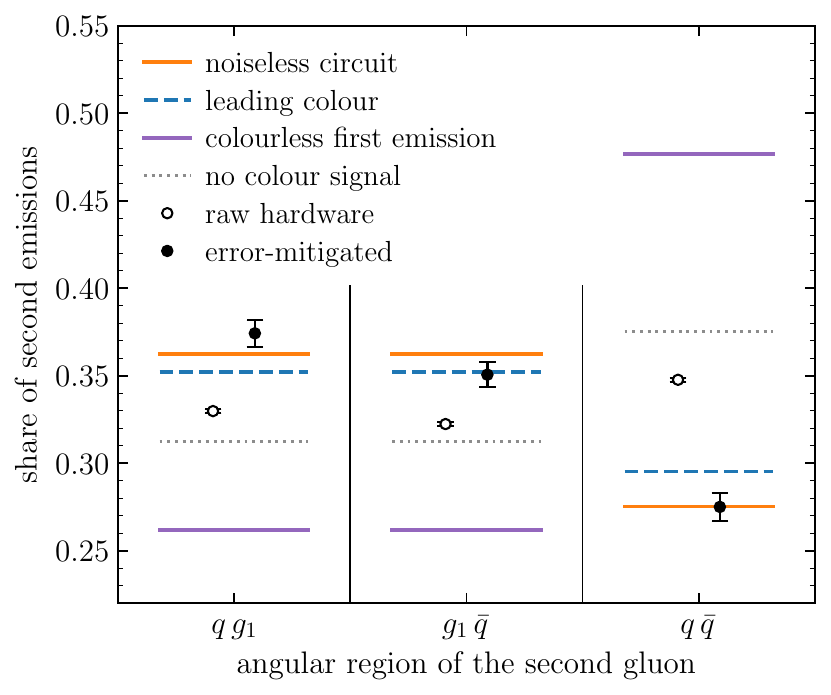}\label{fig:kinematic:b}}
  \caption{\textbf{Gluon multiplicity and angular distribution of the second gluon in a two-gluon kinematic shower.}
  Open circles denote raw data and filled circles error-mitigated data; in (b), the same linear relation is applied to all three regions at each attempt. Solid lines in (a) and orange lines in (b) denote the noiseless circuit at $\dt=0.1$, which is the full-colour prediction. The angular regions in (b) lie between the quark and $g_1$ ($q\,g_1$), between $g_1$ and the antiquark ($g_1\bar q$), and between the quark and the antiquark on the side opposite $g_1$ ($\qqbar$); dashed lines denote leading colour, purple lines a colourless first emission, and dotted lines the shares in the absence of a colour signal (\hyperref[app:directions]{App.}~\ref{app:directions}). Error bars correspond to one standard deviation. Those of the raw data are statistical only; those of the mitigated data include the uncertainty of the mitigation.}
  \label{fig:kinematic}
\end{figure}

Experiment 1 runs the kinematic shower from a back-to-back quark--antiquark pair for five attempts, with at most two gluons, on 12 colour qubits and two flags. Candidate directions are drawn from 12 cells of equal solid angle, excluding the collinear regions around the quark--antiquark axis and the emitted gluon (\hyperref[app:directions]{App.}~\ref{app:directions}). The data consist of 220 circuits, each defined by one sequence of candidate gluons drawn in advance and executed for 400 shots, giving 88,000 shots; the reference circuits account for a further 64,000 shots (\hyperref[app:mitigation]{App.}~\ref{app:mitigation}). All results are averaged over the direction of the first gluon (\hyperref[app:directions]{App.}~\ref{app:directions}). The measured multiplicities agree with the noiseless circuit at every step (Fig.~\ref{fig:kinematic:a}); after five steps the probability of two gluons is $0.568\pm0.012$, compared to 0.569 in the noiseless simulation.

The angular distribution of the second gluon provides a direct test of coherence. After the emission of $g_1$, the second gluon is radiated predominantly by the two dipoles containing $g_1$, each with colour factor $C_A/2=3/2$, while the quark--antiquark dipole contributes with the negative factor $-1/(2N_c)=-1/6$, so that radiation between the quark and the antiquark on the side opposite $g_1$ is depleted. At leading colour, only the two dipoles containing $g_1$ radiate, which accounts for most of the depletion. For a colourless first emission, as in the case of a photon, the intact quark--antiquark dipole would instead favour radiation in that region. The measured fraction of second gluons in the region opposite $g_1$ is $0.275\pm0.008$ (Fig.~\ref{fig:kinematic:b}), which agrees with the full-colour prediction of 0.275. Across the three regions, the shares are consistent with full colour ($\chi^2=3.8$ for two degrees of freedom, $p=0.15$), disfavour leading colour at $2.6\sigma$ and exclude a colourless first emission.

The dotted line in Fig.~\ref{fig:kinematic:b} marks the shares expected in the absence of any colour signal, 0.312, 0.312 and 0.375, which equal the probabilities of proposing a direction in each region, since the proposal densities contain no colour factors (\hyperref[app:directions]{App.}~\ref{app:directions}). Noise that randomises the flags drives the measured shares towards these values, whereas colour coherence moves the $\qqbar$ share below them, and a colourless first emission would move it above to 0.477. The raw $\qqbar$ share, $0.348\pm0.004$, already lies $6.7\sigma$ below the no-signal value, so that the depletion opposite $g_1$ is visible before mitigation, under the assumption that noise acts identically on all regions and leaves the colour state intact (\hyperref[app:mitigation]{App.}~\ref{app:mitigation}).

\subsection{Colour-state dependence of the emission rate}
\label{sec:rates}

Experiment 2 starts the fixed-weight shower from a quark, an antiquark and two gluons, prepared in one of two colour-singlet states, and measures the third emission.
The \emph{shower state} is the state that the fixed-weight shower produces after two emissions from the quark--antiquark pair. In the \emph{singlet-pair state}, the quark--antiquark pair and the gluon pair are each in a colour singlet, as might be produced by the independent decays of two colourless particles, such as $Z\to\qqbar$ and $H\to gg$ in $ZH$ production. We then perform up to three attempts at a third emission, on 16 colour qubits and one or two flags. The data consist of six circuits, one for each state and each number of attempts, executed for 50,000 shots each, giving 300,000 shots, together with eight reference circuits for each of the six (\hyperref[app:mitigation]{App.}~\ref{app:mitigation}). The colour register is read out at the end of every circuit, and shots whose readout is inconsistent with an overall colour singlet are discarded, which leaves 17.0\% of the shots for the singlet-pair state and 13.8\% for the shower state after one attempt. The emission probability in a later attempt is evaluated on the shots without an earlier emission, and 0.4\% and 0.9\% of the shots, respectively, remain at the third attempt.

\begin{figure}[htbp]
  \centering
  \includegraphics[width=0.9\linewidth]{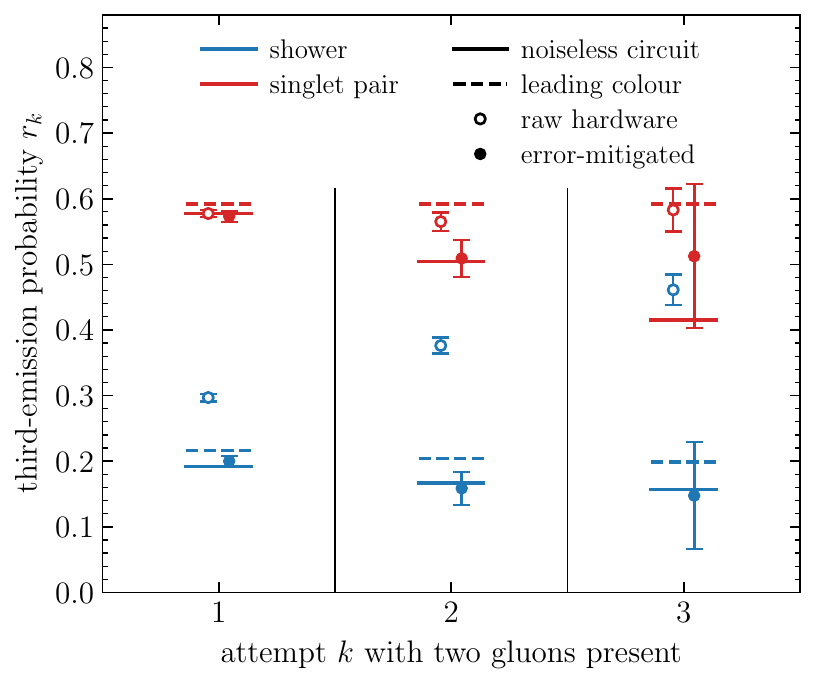}
  \caption{\textbf{Third-emission probability in the fixed-weight shower.}
  Probability $r_k$ of a third emission in the $k$-th attempt, given that the earlier attempts produced none, for the shower state (blue) and the singlet-pair state (red). Open circles denote raw data and filled circles error-mitigated data; the same linear relation is applied to both states at each attempt. Solid lines denote the noiseless circuit at $\dt=0.1$, which is the full-colour prediction, and dashed lines leading colour. Error bars correspond to one standard deviation. Those of the raw data are statistical only; those of the mitigated data include the uncertainty of the mitigation.}
  \label{fig:fixedweight}
\end{figure}

In the first attempt, the error-mitigated emission probability is $0.573\pm0.008$ for the singlet-pair state and $0.200\pm0.008$ for the shower state, compared with 0.578 and 0.192 for the noiseless circuit (Fig.~\ref{fig:fixedweight}). In the singlet-pair state, the two pairs radiate independently, whereas in the shower state the correlations between the pairs interfere destructively. The difference is already present in the raw probabilities, $0.577\pm0.005$ and $0.297\pm0.006$, whose uncertainties are statistical only, and it cannot be reversed by any increasing mitigation relation common to both states.

\subsection{Colour mixing in the absence of emission}
\label{sec:mixing}

The shots of Experiment 2 in which no third gluon is emitted show how an attempt without emission changes the colour state: the Sudakov operator depletes the components that radiate most strongly. In the singlet-pair state, this lowers the emission probability by $0.064\pm0.030$ between the first and second attempts, compared with 0.074 for the noiseless circuit (Fig.~\ref{fig:fixedweight}).

\begin{figure}[htbp]
  \centering
  \includegraphics[width=0.9\linewidth]{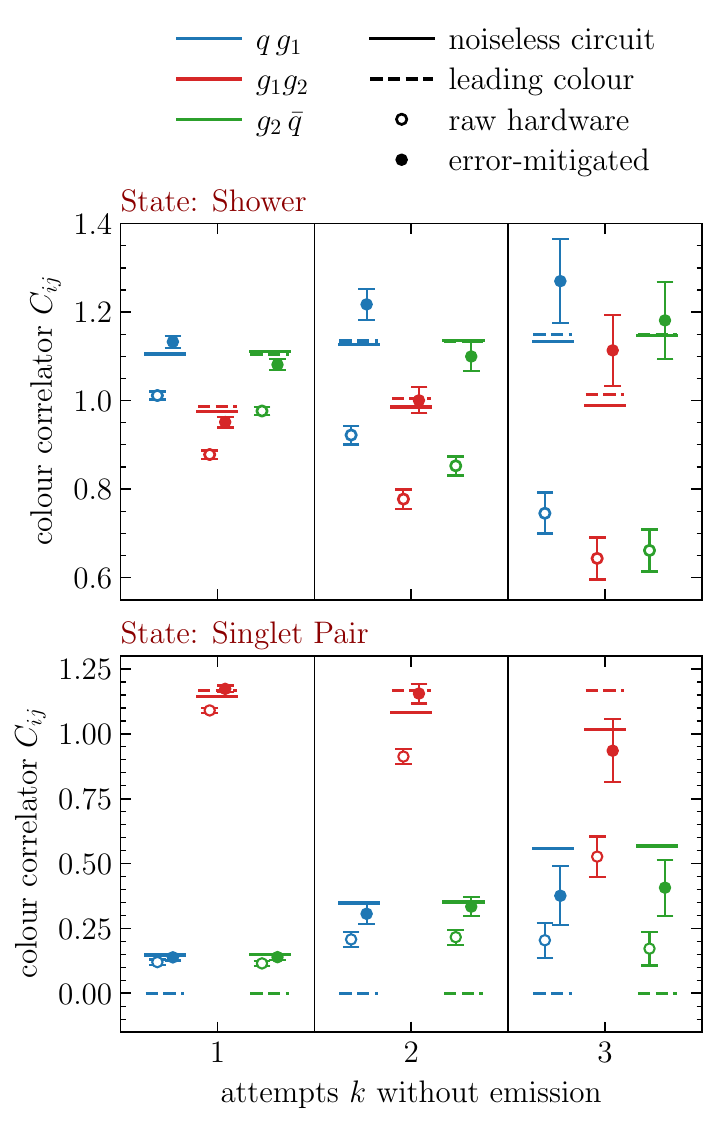}
    \caption{\textbf{Colour correlators of neighbouring colour lines after attempts without emission in the fixed-weight shower.}
  Correlator $C_{ij}=\tfrac32 w-\tfrac16$ of each pair of neighbouring colour lines in the chain $q\,g_1 g_2\,\bar q$, where $w$ is the probability that the pair forms a colour singlet, after $k$ attempts without emission, for the shower state (upper) and the singlet-pair state (lower). The pairs are $q\,g_1$ (blue), $g_1g_2$ (red) and $g_2\,\bar q$ (green). Open circles denote raw data and filled circles error-mitigated data; for each pair, the same linear relation is applied to both states at each attempt. Solid bars denote the noiseless circuit at $\dt=0.1$, which is the full-colour prediction, and dashed bars leading colour. Error bars correspond to one standard deviation. Those of the raw data are statistical only; those of the mitigated data include the uncertainty of the mitigation.}
  \label{fig:correlators}
\end{figure}

The correlations between colour lines show the change more directly (Fig.~\ref{fig:correlators}). For the shots without emission, and for each pair of neighbours $i$ and $j$ in the chain $q\,g_1 g_2\,\bar q$, we measure the probability $w$ that the colour line $\ell$ of $i$ and the anticolour line $\ell'$ of $j$ form a colour singlet. The colour correlator of the two lines is then $C_{ij}=-\langle\mathbf T_\ell\cdot\mathbf T_{\ell'}\rangle=\tfrac32 w-\tfrac16$, which vanishes for uncorrelated lines $(w=1/9)$ and equals $\CF$ for a singlet $(w=1)$. In the singlet-pair state, the quark and the antiquark are initially uncorrelated with the gluons, so that the two outer correlators, those of $q\,g_1$ and $g_2\,\bar q$, start at zero. They reach $0.138\pm0.012$ and $0.139\pm0.012$ after one attempt without emission and $0.306\pm0.038$ and $0.334\pm0.038$ after two. Correlations therefore develop between initially uncorrelated particles without any emission. This growth is visible before mitigation, whereas noise driving the register towards a maximally mixed colour state would reduce every correlator towards zero. In the shower state, all three pairs are strongly correlated from the outset and change little.

At leading colour, the correlators of the singlet-pair state do not change: the two outer correlators remain exactly zero and the $g_1g_2$ correlator remains at its initial value of $7/6$ (dashed bars in Fig.~\ref{fig:correlators}). The quark is colour-connected to the antiquark and the two gluons to each other, and an evolution that is diagonal in the colour flows leaves these connections unchanged. The measured growth therefore originates in the terms of the Sudakov operator that mix different colour flows, which are absent at leading colour. In the shower state, by contrast, leading and full colour nearly coincide. Its small admixture of the colour flow with the two gluons interchanged is depleted by attempts without emission at leading colour as well, so that the correlators are sensitive to colour mixing mainly in the singlet-pair state.

\section{Outlook}
\label{sec:discussion}

Although the showers studied here can be simulated classically, much larger ones cannot: the colour space grows exponentially with the number of gluons, whereas the register grows only linearly and the number of gates quadratically. A shower of 20 gluons requires 85 qubits and, even with a single attempt at each multiplicity, about $2.4\times10^4$ two-qubit gates on a fully connected device. This is more than twenty times the deepest circuit run here and will probably require error-corrected hardware. Native qutrits would halve the register by storing each colour line in a single qutrit. Longer showers also modify two elements of the present experiments. First, the rotation angles of an attempt depend on the momenta of the gluons already emitted, and hence on the outcomes of earlier attempts; with at most two gluons, as here, they can be computed in advance and selected by classical feed-forward (\hyperref[app:device]{App.}~\ref{app:device}), but in general they must be computed while the circuit runs, which requires dynamic circuits with real-time classical computation~\cite{Deliyannis:2022uyo}. Second, the error mitigation relies on reference circuits whose noiseless values are computed classically; beyond the sizes that can be simulated, the references must be restricted to circuits that remain classically tractable, as in Clifford data regression~\cite{Czarnik:2021cdr}.

Since momenta enter only through classically computed rotation angles, refinements of the kinematics, including recoil and energy conservation, leave the quantum circuits unchanged, and the separation of colour and kinematics persists at higher orders~\cite{Platzer:2022jny}. Each shower yields an event of unit weight, with the momenta of its gluons, from which any observable can be computed classically. A natural next step is to include coloured particles in the initial state. These introduce Coulomb exchanges, which do not commute with emission and give rise to super-leading logarithms~\cite{Forshaw:2006fk, Becher:2021zkk} and to the breakdown of collinear factorisation~\cite{Catani:2011st,Forshaw:2012bi}. Since the Coulomb exchange changes the colour state without changing its norm, it can be applied directly to the colour register as a gate, with no flag. The simplest such process, quark--quark scattering with a veto on radiation between the outgoing jets, involves four quark lines and one candidate gluon, a register of the size used in Experiment~1. The first super-leading logarithm arises with one further gluon and a register of the size used in Experiment~2.

\paragraph*{Acknowledgements.}
We are particularly grateful to Simon Pl\"atzer: the amplitude-level description of soft-gluon evolution on which this work is built grew out of a long collaboration between him and one of us (J.R.F.), and his understanding of colour evolution beyond leading colour has informed it throughout. The \href{https://docs.haiqu.ai/}{Haiqu SDK} was used for the execution of circuits and their mitigation. R.J. thanks Callsign Ltd for financial support. J.Y.A. is supported by the Institute for Particle Physics Phenomenology Associateship Scheme and by the Royal Society under grant no. IES/R2/252139. We acknowledge the use of IBM Quantum services for this paper. This work was supported through the \href{https://haiqu.ai/academic}{Haiqu Academic Program}.

\paragraph*{Use of artificial intelligence.}
We made extensive use of ChatGPT-6.3 Astra (OpenAI) and Claude Fable 5.2 (Anthropic) throughout this project, including in the exploration and development of ideas, the derivation and checking of analytical results, the development and testing of software, the analysis of numerical results and the preparation of the manuscript. The authors take full responsibility for the scientific content of this work.

\appendix

\section{Soft-gluon evolution}
\label{app:evolution}

Throughout, we work in the soft approximation and assume all particles are massless, $p_i=E_i(1,\hat p_i)$. A candidate gluon has momentum $k=E(1,\hat k)$ and one of two transverse linear polarisation vectors $\varepsilon_\lambda=(0,e_\lambda)$. Particle $i$ enters Eq.~\eqref{eq:current} with the eikonal factor
\begin{equation}
  c_i(\xi) = E\,\frac{p_i\cdot\varepsilon_\lambda}{p_i\cdot k} = -\frac{\hat p_i\cdot e_\lambda}{1-\hat p_i\cdot\hat k} , \qquad \xi=(\hat k,\lambda),
  \label{eq:eikonal}
\end{equation}
in which all energies cancel. With the measure $\int\mathrm d\mu(\xi)=\sum_\lambda\int\mathrm d\Omega_{\hat k}/4\pi$ and $t=(\alpha_s/\pi)\ln(Q/E)$ at fixed coupling, the evolution variable carries the logarithm of the energy. Because the current diverges for a gluon collinear with an emitter, we set $J_n(\xi)=0$ whenever $1-\hat p_i\cdot\hat k<\delta$ for any existing particle, in both terms of Eq.~\eqref{eq:master}, with $\delta=1-\cos25^\circ$ in the experiments (\hyperref[app:directions]{App.}~\ref{app:directions}). Soft evolution also contains a Coulomb term, but when all particles are outgoing it is a multiple of the identity on a colour singlet and drops out of Eq.~\eqref{eq:master}. Since a newly emitted gluon enters later currents through its momentum and colour charge but not through its polarisation, no polarisation register is required. Recoil, event-by-event energy conservation and the running of the coupling are not included.

\section{Accuracy of the emission}
\label{app:accuracy}

For any step size, the branch operators $K_b=\langle b|U|0\rangle_f$ of Eq.~\eqref{eq:branches} satisfy $K_0^\dagger K_0+K_1^\dagger K_1=1$, so that the measurement of the flag is trace-preserving. Their expansions $K_0=1-\dt\,G+\mathcal O(\dt^2)$ and $K_1=-i\sqrt{\dt}\,J+\mathcal O(\dt^{3/2})$ reproduce Eq.~\eqref{eq:master} with an error of order $\dt^2$ per step and of order $\dt$ over a fixed evolution time. This holds for any proposal density $g(\xi)$ that is normalised with respect to $\mathrm d\mu$ and non-zero wherever the current is non-zero: with the current $J/\sqrt g$, the proposal cancels on averaging over directions,
\begin{align}
  \int\!\mathrm d\mu\, g\,K_1\rho K_1^\dagger &= \dt\!\int\!\mathrm d\mu\,J\rho J^\dagger + \mathcal O(\dt^2) , \label{eq:proposal}\\
  \int\!\mathrm d\mu\, g\,K_0\rho K_0^\dagger &= \rho-\dt\,\{G_n,\rho\}+\mathcal O(\dt^2) , \label{eq:proposal0}
\end{align}
and affects only the finite-step error and the sampling efficiency.

Within one attempt, the $L$ blocks of a sweep are applied in sequence, $\tilde U=E_L(\sqrt{\dt})\cdots E_1(\sqrt{\dt})$, with $E_\ell(\epsilon)=e^{-i\epsilon B_\ell}$ and $B_\ell=A_\ell\otimes|1\rangle\langle0|_f+\mathrm{h.c.}$ In $A_\ell$, the generator $\mathbf T^a_\ell$ is the fundamental generator $T^a$ on a colour line and $\bar T^a=-(T^a)^*$ on an anticolour line. Since $A_\ell^\dagger A_m=A_m^\dagger A_\ell$, the commutator $[B_\ell, B_m]$ vanishes on states with an empty candidate and flag 0, and $\tilde U$ agrees with $U$ up to order $\dt$. At finite step size, the result depends on the order of the lines and on the shift of the weights (\hyperref[app:fixedweight]{App.}~\ref{app:fixedweight}). The treatment of the two lines of a gluon in separate blocks also transfers a small amplitude out of the octet of that gluon, with a probability $L_8$ that decreases as $\dt^2$ (Table~\ref{tab:continuum}); this component is not projected out.

\section{Weight shifts and the fixed-weight shower}
\label{app:fixedweight}

In the fixed-weight shower, the factors $c_i(\xi)$ are replaced by the constants $(c_q,c_{\bar q},c_{g_1},c_{g_2})=(1,-1,\tfrac12,-\tfrac12)$, so that a single jump operator $J_n$ exists at each multiplicity and, on colour singlets,
\begin{equation}
  G_n=\tfrac12 J_n^\dagger J_n=\tfrac12\sum_{i<j}(c_i-c_j)^2\,(-\mathbf T_i\cdot\mathbf T_j) .
  \label{eq:fixedG}
\end{equation}
The common shift of Sec.~\ref{sec:symmetry}, $c_i\to c_i+\kappa$, removes one emitter from each sweep, and each line of particle $i$ then carries the weight $w_\ell=c_i+\kappa$. In the kinematic shower, the same shift removes the reference particle of \hyperref[app:device]{App.}~\ref{app:device}.
In Experiment 2, the shifts $\kappa_0=1$, $\kappa_1=-\tfrac12$ and $\kappa_2=\tfrac12$ remove $\bar q$, $g_1$ and $g_2$ from the sweeps with zero, one and two gluons present, and the third-emission sweep acts on the lines $u_1,v_1,\bar q,q$ in that order. The shower state is produced by the first two emissions of the same circuit, with second-emission line order $\bar q,q$; it is the same whichever attempts produce the two emissions, and is therefore prepared directly. The singlet-pair state is $|\Omega\rangle_{\qqbar}\otimes 8^{-1/2}\sum_a|a\rangle_{g_1}|a\rangle_{g_2}$. The \emph{fixed-weight benchmark}, a shower started from the quark--antiquark pair that is shown in Fig.~\ref{fig:history} and used for the classical checks in Table~\ref{tab:continuum} and \hyperref[app:compilation]{App.}~\ref{app:compilation}, uses a uniform shift $\kappa=1$, line order $u_1,v_1,q$, and a capacity of two gluons. A shower with capacity $N$ is defined by $J_N=0$, and events reaching the capacity are retained.

\section{Exact gates for one block}
\label{app:gates}

The form of Eq.~\eqref{eq:rotation} follows from the representations of the colour group. A colour line and a candidate that is either empty or occupied have 27 joint states, which form four multiplets under colour rotations,
\[
\mathbf 3\otimes(\mathbf 1\oplus\mathbf 8) = \mathbf 3_{\rm empty}\oplus\mathbf 3_{\rm emitted}\oplus\bar{\mathbf{6}}\oplus\mathbf{15}\ ,
\]
and correspondingly for an anticolour line. The three states $|x,\Omega\rangle$ are the $\mathbf 3_{\rm empty}$ and the three states $|b_x\rangle$ the $\mathbf 3_{\rm emitted}$; the other 21 states, which have a gluon in the candidate and which we call inactive, form the $\sixbar$ and the $\mathbf{15}$. Since $A_\ell$ is unchanged by a simultaneous colour rotation of the line and the candidate, Schur's lemma allows it to connect only multiplets that transform in the same way, here the two triplets, and requires it to do so with the same strength for each of their three members. The block therefore leaves the inactive states unchanged. They are nevertheless occupied in general: when a block acts after another line of the sweep has emitted, its own line and the candidate are in a superposition that includes the inactive states.

Let $X|x\rangle=|x+1\bmod3\rangle$, $Z|x\rangle=\omega^x|x\rangle$ and $\omega=e^{2\pi i/3}$. The states $|\Phi_{pz}\rangle=\big((X^pZ^z)^\dagger\otimes1\big)|\Omega\rangle$, $p,z\in\{0,1,2\}$, form an orthonormal basis of a colour--anticolour pair, with $|\Phi_{00}\rangle=|\Omega\rangle$ and the remaining eight spanning the octet, and $D$ is defined by $D|\Phi_{pz}\rangle=|p,z\rangle$. For a colour line, $|b_x\rangle=\CF^{-1/2}\sum_a T^a|x\rangle\otimes|a\rangle$, with $|a\rangle=\sqrt6\,(T^a\otimes1)|\Omega\rangle$, and in the label basis
\begin{equation}
  (1\otimes D)|b_x\rangle = \frac{1}{\sqrt8}\sum_{(p,z)\neq(0,0)} X^pZ^z|x\rangle\otimes|p,z\rangle .
  \label{eq:labels}
\end{equation}
A controlled subtraction removes $X^p$ from the line and a controlled phase removes $Z^z$, after which the candidate holds the equal superposition of the eight non-zero labels for every $x$; a unitary $U_{\rm col}$ on the pair, leaving $|0,0\rangle$ invariant, maps this superposition to the single label $|1,0\rangle$. This sequence, and its counterpart for an anticolour line, is the transformation $V_\sigma$ of Sec.~\ref{sec:symmetry}. Although the individual gates do not commute with colour rotations, the product $D^\dagger V_\sigma^\dagger R_f(\eta_\sigma\theta_\ell)\,V_\sigma D$ does, and equals $E_\ell$ exactly. For $N_c$ colours, with $|\Omega\rangle=N_c^{-1/2}\sum_x|x,\bar x\rangle$, $|a\rangle=\sqrt{2N_c}\,(T^a\otimes1)|\Omega\rangle$ and $\CF=(N_c^2-1)/(2N_c)$, the same construction yields a rotation between the empty and emitted copies of the source representation with angle $\sqrt{\dt}\,w_\ell\sqrt{\CF}$. The use of symmetry to restrict the form of gates is familiar from variational circuits~\cite{Meyer:2022fjx, Nguyen:2022lww, East:2023nwl}, in which the gates retain free parameters that are optimised; here the angle of each rotation is fixed by Eq.~\eqref{eq:angle}.

\section{Compilation and resources}
\label{app:compilation}

With each qutrit encoded in two qubits according to $|0\rangle\to|00\rangle$, $|1\rangle\to|01\rangle$ and $|2\rangle\to|10\rangle$, a block acts on six colour qubits and the flag and must be correct on the 27-dimensional space spanned by a line with an empty candidate and flag 0 or an occupied candidate and flag 1, for inputs entangled with the rest of the register. Its action elsewhere, for example on an empty candidate with flag 1 or on the unused fourth state of a pair of qubits, is unconstrained, and we use this freedom to shorten the compiled circuits, an idea related to initial-state-dependent circuit optimisation~\cite{Jang:2022nun, Kaji:2025rtd}.
In terms of the binary labels $p=p_0+2p_1$ and $z=z_0+2z_1$ of the candidate, the rotation $R_f(\phi)$ consists of a CNOT gate with the flag as control and $p_0$ as target, an $R_x(2\phi)$ rotation of the flag controlled on $p_1=z_0=0$, and a second CNOT gate on the same pair. The transformations $V_\sigma$ were obtained by numerical optimisation of six-qubit circuits initialised from the analytic qutrit gates, subject to the mappings of Sec.~\ref{sec:symmetry} with a single common phase and to the exclusion of the 21 inactive states from the activation pattern of the rotation. A fresh candidate is initialised as $|0000\rangle$, and on this known input the first rotation of an attempt reduces to $R_x(2\phi)$ on the flag and one CNOT. Each compiled block agrees with the exact $E_\ell$ on the 27-dimensional space to an operator-norm error below $8.9\times10^{-7}$ for the angles tested, and the 13-qubit benchmark circuit agrees with an ordered qutrit calculation to a trace distance of $3.6\times10^{-7}$ on the joint state of measurement record and colour register. The costs of the components are listed in Table~\ref{tab:gates}. With the antiquark removed and the lines ordered $u_1,v_1,\dots,u_n,v_n,q$, an attempt with $n\ge1$ gluons present has $2n+1$ radiating lines and contains one first rotation, $2n$ subsequent rotations and $2n$ changes of basis of each type, since the first block needs none before its rotation and the one that follows the last block belongs to the decoder. These components sum to $124n+1$ gates, which the cancellations noted in the caption of Table~\ref{tab:gates} reduce to $120n+3$.

\begin{table}[htbp]
  \caption{Two-qubit gate counts on a fully connected device. Upper part: CNOT gates per component, excluding rotation costs and surrounding changes of basis. Lower part: one attempt in the presence of $n$ gluons, excluding the decoder, with the qubit count including the candidate. The assembled counts are lower than the sum of the components by $4n-2$ gates, owing to cancellations at the junctions between neighbouring circuits.}
  \label{tab:gates}
  \begin{tabular}{lr}
    Component & CNOT gates \\
    \colrule
    First rotation of an attempt & 1 \\
    Each subsequent rotation & 8 \\
    Change of basis, colour line & 25 \\
    Change of basis, anticolour line & 29 \\
    Decoder after the first emission & 37 \\
    Decoder after each subsequent emission & 38 \\
    \midrule
  \end{tabular}
  \begin{tabular}{rrrr}
    Gluons present, $n$ & qubits & CNOT gates & CNOT depth \\
    \colrule
    0 & 9 & 1 & 1 \\
    1 & 13 & 123 & 95 \\
    2 & 17 & 243 & 189 \\
    3 & 21 & 363 & 283 \\
    4 & 25 & 483 & 377 \\
    5 & 29 & 603 & 471 \\
    \midrule
  \end{tabular}
\end{table}

\section{Implementation on IBM Phoenix}
\label{app:device}

The experiments were performed in November 2026 on \texttt{ibm\_phoenix}, an IBM Nighthawk r2 superconducting processor with 120 programmable qubits arranged on a square lattice. We used the controlled-$Z$ (CZ) gate as our native two-qubit gate. The device circuits implement the same ordered product of blocks in a form adapted to nearest-neighbour coupling. The flag is redundant during the sweep, since, with $H_\ell=A_\ell+A_\ell^\dagger$ acting on the colour register alone, the map $|\psi,\Omega\rangle\to|\psi,\Omega,0\rangle$, $|\psi,a\rangle\to|\psi,a,1\rangle$ intertwines $e^{-i\epsilon H_\ell}$ with $E_\ell(\epsilon)$; the application of $e^{-i\epsilon H_\ell}$ for each line, followed by a test of whether the candidate pair has left the singlet, therefore yields the same emission probability and the same conditional state for either outcome.  By the completeness relation of the generators~\cite{Haber:2019SUN}, $H_\ell$ acts only within the space spanned by the ranges of two projectors onto the singlet of a colour line and an anticolour line, where $P_\Omega(\ell,\ell')$ denotes the projector of a colour line $\ell$ and an anticolour line $\ell'$ onto their singlet: $P=P_\Omega(u,v)$ for the candidate pair, with colour line $u$ and anticolour line $v$, and $P'=P_\Omega(\ell,v)$ for a colour line $\ell$ or $P'=P_\Omega(u,\ell)$ for an anticolour line. For $|\theta_\ell|\le0.79$, each block is reproduced exactly by four gates,
\begin{equation}
  e^{-i\sqrt{\dt}\,H_\ell}=e^{-i\beta_4P'}\,e^{-i\beta_3P}\,e^{-i\beta_2P'}\,e^{-i\beta_1P} ,
  \label{eq:fourgates}
\end{equation}
with angles $\beta_j$ fixed by $\theta_\ell$, which does not exceed 0.77 in our circuits. The same angles reproduce the block with the four gates in the reverse order. Each gate costs 16 CZ gates on the square lattice. Since the candidate is empty at the start of a sweep and is tested at its end, a gate on $P$ that starts or ends a sweep changes only a phase and is omitted, and gates on $P$ in adjacent blocks are merged, which leaves 3, 6 and 13 gates per sweep in the presence of zero, one and two gluons. After the sweep, a single test writes the candidate's occupation onto a neighbouring flag qubit, which is measured mid-circuit and not reset; the late coupling of the flag avoids idling during the rotations. The decoder is absorbed into the rotations, since the gluon remains in the physical colour basis throughout. Idle qubits are protected by dynamical decoupling~\cite{Viola:1999dd}, with one XY4 sequence in each idle window of the colour qubits; the flags, which idle for at most 0.6~$\mu$s during a test and otherwise hold a measured bit, are not decoupled, and no gate twirling is applied. The qubit assignment was chosen by hand based on the device calibration on the day of the experiment; with this assignment fixed, the \texttt{Qiskit} transpiler at optimisation level 3 removes at most four of the 434 to 1,032 CZ gates in the fixed-weight circuits.

For the kinematic shower, one flag is placed beside each gluon register, for a total of 12 colour qubits and two flags. In the absence of gluons, the antiquark serves as the reference particle, $c_i\to c_i-c_{\bar q}$, so that only the quark line acts, whereas in the presence of one gluon the gluon serves as the reference and the sweep acts on $\bar q$ and then $q$.
Each flag is measured mid-circuit and updates a two-bit classical register that records whether the first and second gluons have been emitted; this register then selects, via classical feed-forward, whether the zero-gluon or one-gluon sweep is applied at the next step. Both sweeps are padded with explicit delays to the same duration of 8.4~$\mu$s, so that the timing of a step does not depend on the record, and each sweep contains the same gates on the same qubits at every step, with only the rotation angles differing.
Including state preparation, routing and readout, these circuits contain 440 to 713 CZ gates. For the fixed-weight shower, separate circuits terminate after one, two or three attempts at the third emission, with a single readout of the colour register at the end; they use 16 colour qubits and one flag, or two flags for more than one attempt, and contain 520, 776 and 1,032 CZ gates for the shower state and 434, 690 and 946 for the singlet-pair state.

\section{Sampling of directions}
\label{app:directions}

Sampling is restricted to the direction and linear polarisation of a candidate, with no energy assigned and emissions ordered by the step counter. Directions lie on 12 cells, each covering a fraction $\omega_d=1/14$ of the full solid angle, obtained from the 14 points of a Fibonacci grid, whose components along the quark direction are $\hat z_i=1-(2i+1)/14$ for $i=0,\dots,13$, by removing the two within $25^\circ$ of the quark--antiquark axis; candidates within $25^\circ$ of $g_1$ are not proposed. For a direction $d$ and polarisation $\lambda$ proposed with probability $\pi_{d\lambda}$ (so that the proposal density of Sec.~\ref{sec:step} is $g=\pi_{d\lambda}/\omega_d$ on cell $d$), the lines of particle $i$ carry the weight
\begin{equation}
  w_i = \mathcal N\sqrt{\frac{\omega_d}{\pi_{d\lambda}}}\,\big(c_i-c_{\rm ref}\big) ,
  \label{eq:weights}
\end{equation}
where $c_{\rm ref}$ is the factor of the reference particle of \hyperref[app:device]{App.}~\ref{app:device}. The constant $\mathcal N$, which amounts to a choice of the unit of $t$, is fixed by an emission probability per attempt of 0.344 before the first emission, corresponding to 3.925 per unit $t$. The first gluon is proposed with $\pi_{d\lambda}\propto\omega_d(c_q-c_{\bar q})^2$ and the second with $\pi_{d\lambda}\propto\omega_d[(c_q-c_{\bar q})^2+(c_q-c_{g_1})^2+(c_{\bar q}-c_{g_1})^2]$, both normalised over the allowed directions. The proposals contain no colour factors, so that the colour factors of the dipoles and their interference originate entirely from the quantum current.

A sequence consisting of a direction for $g_1$ and one candidate for each subsequent step determines the gate angles of one circuit. For the first gluon, the proposal cancels the angular dependence of the weight, so that the first-emission rotation is identical for every direction. The direction of $g_1$ can therefore be drawn once, and the subsequent weights depend on the record only through that direction, so that the step-by-step algorithm is reproduced on average for up to two gluons. The 220 sequences cover all 12 directions of the first gluon, with more sequences for directions with larger dipole probability; results are averaged per first-gluon direction and combined according to their dipole probabilities.

The quark and antiquark lie along the $z$ axis and, together with $g_1$, define the event plane. The direction of a second gluon is projected onto this plane, and $\vartheta_2$ denotes the angle of the projection measured from the quark towards $g_1$, which lies at $\vartheta_1$. The regions are defined as $q\,g_1$ ($0<\vartheta_2<\vartheta_1$), $g_1\bar q$ ($\vartheta_1<\vartheta_2<\pi$) and $\qqbar$ ($-\pi<\vartheta_2<0$). With $h_A$ the conditional second-emission probability for region $A$, averaged over steps with weights given by the number of eligible attempts, and $\bar\pi_A$ the probability of proposing a direction in $A$, averaged over $g_1$, the share is $F_A=\bar\pi_Ah_A/\sum_B\bar\pi_Bh_B$. The comparison values use the same grid, cuts, and proposals; for a colourless first emission, only the original dipole radiates, and the leading-colour values omit the $-1/(2N_c)$ term. For these two comparisons, the emission probability per attempt is obtained from the corresponding emission rate $\Gamma$ as $\sin^2\!\sqrt{\Gamma\dt}$, the probability given by a single rotation of the circuit with that rate (Eqs.~\eqref{eq:rotation} and~\eqref{eq:angle}). If the emission probability were the same in every region (no colour signal), the shares would equal the proposal probabilities, $F_A=\bar\pi_A=(0.312,0.312,0.375)$.

\begin{table}[htbp]
  \caption{Finite-step accuracy of the fixed-weight benchmark
  described in \hyperref[app:fixedweight]{App.~\ref*{app:fixedweight}},
  with one sweep per attempt and evolution to $t=0.5$.
  (a) Gluon multiplicity probabilities for the circuit and
  the continuum.
  (b) Trace distance $D_{\rm tr}$ between the circuit state,
  averaged over measurement records, and the continuum state,
  and total probability $L_8$ outside the octets of the
  retained gluons. The trace distance decreases linearly with $\dt$, whilst the
probability of octet leakage decreases quadratically.}
  \label{tab:continuum}
  \begin{ruledtabular}
  \begin{tabular}{lrr}
    \multicolumn{3}{l}{\textbf{(a) Gluon multiplicities}
    \quad ($\dt=0.1$)} \\[4pt]
    Gluons, $n$ & Circuit & Continuum \\
    \colrule
    0 & 0.05265 & 0.06948 \\
    1 & 0.40423 & 0.34261 \\
    2 & 0.54312 & 0.58790 \\[3pt]
    \colrule
    \multicolumn{3}{l}{\rule{0pt}{2.5ex}
    \textbf{(b) Convergence to the continuum}} \\[4pt]
    Step size, $\dt$ & $D_{\rm tr}$ & $L_8$ \\
    \colrule
    0.1     & 0.08965 & $1.901\times10^{-3}$ \\
    0.05    & 0.04428 & $4.947\times10^{-4}$ \\
    0.025   & 0.02203 & $1.256\times10^{-4}$ \\
    0.0125  & 0.01099 & $3.162\times10^{-5}$ \\
    0.00625 & 0.00549 & $7.930\times10^{-6}$ \\
  \end{tabular}
  \end{ruledtabular}
\end{table}

\section{Finite-step accuracy and the continuum limit}
\label{app:continuum}

The noiseless predictions apply the same ordered blocks as the circuits, with identical step, shifts and line order; the continuum limit is the solution of Eq.~\eqref{eq:master} with the same jump operators and capacity. For the fixed-weight benchmark, the unique colour states with no gluon and with one gluon emit at rates $16/3$ and $37/12$ per unit $t$, and Table~\ref{tab:continuum} shows that the circuit converges to the continuum at first order in $\dt$. For the kinematic shower, the largest difference in any $P(n,t)$ between the noiseless circuit and the continuum over $t\le0.5$ is 0.102, 0.046 and 0.022 at $\dt=0.1$, 0.05 and 0.025, respectively. For the fixed-weight shower with three gluons, the corresponding difference is 0.106 at $\dt=0.1$, and at $t=0.5$ the continuum limit gives $P(3)=0.208$, compared with 0.133 for the circuit. Since these differences exceed the data uncertainties, all comparisons in the main text refer to the circuit.

\section{Error mitigation}
\label{app:mitigation}

\paragraph*{Linear response.}
On an error-free device, the fraction $R$ of shots with flag outcome 1 equals the conditional emission probability $h$. In the presence of noise, true emissions are partially suppressed, and spurious ones are generated, since a randomised flag reads 1 with probability one half and a randomised candidate pair lies outside the singlet with probability eight ninths. For a circuit executed correctly with probability $1-p$ and otherwise raising the flag with a probability $h_\infty$ that does not depend on $h$, the measured fraction $R=(1-p)h+p\,h_\infty$ is a linear function of $h$ with a non-zero intercept. For a quantity read out after $k$ steps or attempts, which we call depth $k$, we therefore assume
\begin{equation}
  R_{c,k}=a_k+s_k\,x_{c,k}+\epsilon_{c,k} ,
  \label{eq:line}
\end{equation}
where $c$ labels a circuit of that depth, $x_{c,k}$ its noiseless value and $\epsilon_{c,k}$ binomial shot noise. The parameters $(a_k,s_k)$ are determined by weighted least squares from reference circuits sharing the two-qubit gates and timing of the circuit of interest and differing only in single-qubit angles, in the manner of Clifford data regression~\cite{Czarnik:2021cdr, Lowe:2021} and noise-estimation circuits~\cite{Urbanek:2021nec, Farrell:2024odr}, reviewed in Ref.~\cite{Cai:2023qem}. When $\chi^2_k$ of the fit exceeds its number of degrees of freedom $\nu_k$, the covariance matrix $V_k$ of $(a_k,s_k)$ is inflated as $V_k\to\max(1,\chi^2_k/\nu_k)\, V_k$, which we refer to as the inflation rule. A measured value $R\pm\sigma_R$ is mitigated by inversion of Eq.~\eqref{eq:line},
\begin{equation}
  \hat x=\frac{R-a_k}{s_k} , \qquad
  \sigma_{\hat x}^2=\frac{\sigma_R^2+V_{k,aa}+2\hat x\,V_{k,as}+\hat x^2V_{k,ss}}{s_k^2} .
  \label{eq:inversion}
\end{equation}
The uncertainties of probabilities constructed from several mitigated rates, such as the multiplicities of Fig.~\ref{fig:kinematic:a}, are obtained by sampling the rates within their uncertainties, and for the kinematic shower the spread associated with the finite set of sequences, estimated by drawing new sequences on the same grid, is added in quadrature. The mitigation applies to probabilities, as averages over shots, and not to individual shots.

\paragraph*{One line per depth, shared by the regions or states in a figure.}
A line fitted separately to each angular region or colour state, on references whose noiseless values derive from the model under test, can pull the mitigated value of that region or state towards the prediction of that model. We therefore fit one line per circuit depth and readout quantity on all references of that depth, and apply it to all regions or states compared in a given figure (Table~\ref{tab:shared}). For the kinematic shower, the references have the form of the circuits of interest with every weight multiplied by $\gamma=0.50$, 0.75, 0.90 or 1.15. They were executed for 160 sequences drawn independently from the same proposal, 40 for each value of $\gamma$, with 400 shots each, in the same jobs as the circuits of interest. One line per step and emission mitigates all three angular regions. For the second emission, the line of each step is fitted on the reference points of the three regions kept apart (three regions and four values of $\gamma$, 12 points), so that differences between the regions enter its $\chi^2/\nu$. Separate lines for the three regions of Fig.~\ref{fig:kinematic:b} reduce $\chi^2$ significantly at steps 2 and 4 ($p=2\times10^{-4}$ and $6\times10^{-3}$) but not at steps 3 and 5 ($p=0.28$ and $0.81$), and the single lines of steps 2 and 4, with $\chi^2/\nu=2.52$ and $2.71$, have their uncertainties enlarged by factors of 1.59 and 1.64 through the inflation rule.

The dependence of the response on the step and on the region originates in two effects, the degradation of the register of the second gluon before the first attempt to emit it, which we call its first test, and the damage to the colour state. The register of the second gluon remains idle until the step after the first emission, and its first test discriminates true emissions less well the longer it has waited, as shown by the slope of a line fitted to the first tests of the individual reference circuits, $0.59\pm0.02$ at step 2 and $0.08\pm0.03$ at step 5. A test that finds no gluon returns the register to its initial state, so that repeated tests respond alike at every step, with slopes between 0.47 and 0.54. Each step after step 2 combines first tests with repeated tests, the latter making up 43\%, 58\% and 65\% of the tests at steps 3, 4 and 5. The damage to the colour state arises both from false first-emission flags, which the offset of the first-step line places at about one third of the flags at step 1, and from noise that scrambles the colour. Both sources favour the $\qqbar$ region, since a $\qqbar$ pair that is in a singlet radiates as the original dipole. At the end of the circuit, the $\qqbar$ pair is found in a singlet in a fraction $0.170\pm0.009$ of the outcomes with a valid colour readout and no emission, where the noiseless value is 1, and $0.153\pm0.006$ of those with one gluon, where it is 0, compared with $1/9$ for a random colour state. A fit with separate lines for first and repeated tests and one additional parameter, the probability $0.135\pm0.015$ that the $\qqbar$ pair is in a singlet, removes the dependence on the region ($p=0.16$, $0.06$, $0.09$ and $0.36$ at steps 2 to 5) and changes $P(2,0.5)$ from $0.568$ to $0.570$. Since this fit assumes a specific model of the damaged colour state, it serves only as a check, and the single line per step is retained.

In the fixed-weight shower, each state has eight reference preparations, and one line per attempt through all $16$ mitigates both states. The correlators retain one line per attempt and pair of neighbours, fitted on the references of both states, since the pairs correspond to different qubits and a single line per attempt fails to describe them ($\chi^2/\nu=5.0$, $2.7$ and $1.6$ for one, two and three attempts, with leave-one-out pulls up to $6.5$). Even these lines give $\chi^2/\nu$ between 1.0 and 5.1, above one for eight of the nine, which indicates a component of the noise that depends on the colour state and is absorbed into the uncertainties by the inflation rule.

\begin{table}[htbp]
  \caption{Mitigation lines employed for each figure. Each line is fitted to all references at the corresponding depth and shared by the three angular regions in Fig.~\ref{fig:kinematic}b or by the two colour states in Figs.~\ref{fig:fixedweight} and~\ref{fig:correlators}.}
  \label{tab:shared}
  \begin{ruledtabular}
  \begin{tabular}{lll}
    Fig. & Quantity & One line per \\
    \colrule
    \ref{fig:kinematic}a & emission probability & step, emission \\
    \ref{fig:kinematic}b & rate per region & step \\
    \ref{fig:fixedweight} & third-emission rate & attempt \\
    \ref{fig:correlators} & singlet weight & attempt, pair \\
  \end{tabular}
  \end{ruledtabular}
\end{table}

\paragraph*{Symmetry checks.}
In the fixed-weight shower, shots whose final readout of the colour register is inconsistent with a global colour singlet are discarded, a procedure corresponding to symmetry verification~\cite{BonetMonroig:2018sv, McArdle:2019sv}. A shot passes if each of the four pairs of lines read out, the three pairs of neighbours in the chain $q\,g_1g_2\,\bar q$ and the candidate, returns one of the nine labels of Sec.~\ref{sec:symmetry} and the labels sum to zero modulo three in both $p$ and $z$; the fractions that pass are given in Sec.~\ref{sec:rates}. For the kinematic shower, all shots are retained, since a selection on the final colour readout would condition earlier flags on the subsequent evolution. Faults preserving the total colour charge are not detected by these checks.

\paragraph*{Conclusions from the raw data.}
Under the assumption that the rate of every region at step $k$ follows Eq.~\eqref{eq:line} with common $a_k>0$ and $s_k>0$, the raw share of region $A$ takes the form
\begin{equation}
  F^{\rm raw}_A=\zeta\,\bar\pi_A+(1-\zeta)\,\tilde F_A , \qquad 0<\zeta<1 ,
  \label{eq:convex}
\end{equation}
where $\zeta$ is the fraction of raw second emissions arising from the offsets $a_k$, $\tilde F_A$ is the noiseless share with steps weighted by $s_k$, and $\bar\pi_A$ is the share without a colour signal (\hyperref[app:directions]{App.}~\ref{app:directions}). Noise of this form therefore moves each raw share towards $\bar\pi_A$ but not beyond it. The fitted lines have positive offsets and slopes ($0.25$ to $0.52$ and $0.28$ to $0.65$), and predictions folded with them, that is, passed through Eq.~\eqref{eq:line}, lie between their noiseless values and $\bar\pi_A$ for all three colour models. The raw $\qqbar$ share of $0.348\pm0.004$ (shot noise and direction sampling) lies $6.7\sigma$ below $\bar\pi_{\qqbar}=0.375$, whereas a colourless first emission predicts $0.477$, above this value.
This argument holds for noise that acts identically on all regions and leaves the colour state intact; since neither condition holds exactly in this run, it supports, but does not replace, the mitigated comparison.

Folding each prediction with the fitted lines and comparing with the raw counts leaves the data unmodified while retaining the information from the references. The raw multiplicities then yield $\chi^2=4.9$ for 9 degrees of freedom for full colour. This comparison does not test the other two models, since the references are assigned their full-colour values and the fitted lines absorb an overall difference in rate: with the references assigned their leading-colour values instead, the same data give $\chi^2=5.0$ for leading colour and disfavour full colour at $4.6\sigma$. The shares in Fig.~\ref{fig:kinematic:b}, which depend only on the pattern between regions, change little under this replacement, to $0.373$, $0.350$, and $0.277$, and remain consistent with full colour ($\chi^2=3.8$) while disfavouring leading colour at $2.4\sigma$.

\paragraph*{Limitations.}
Probabilistic error cancellation would require a noise model for every layer, including mid-circuit measurements, with a sampling cost that grows exponentially with noise, and zero-noise extrapolation would require deliberately noisier circuits, which the third attempt cannot accommodate. Mitigation with references, by contrast, adds only circuits of the same depth; its limitation is that the noiseless values of complete reference circuits must be computed classically, which is feasible here because of the small system size. Larger showers will require reference families with values known at any size, in combination with Pauli twirling to bring the noise closer to the linear form of Eq.~\eqref{eq:line}~\cite{Wallman:2016rc}.

\bibliography{references}

\end{document}

%% file: figs/fig2_block_circuit.tex
\definecolor{cgreen}{HTML}{2CA02C}
\definecolor{cblue}{HTML}{1F77B4}
\definecolor{corange}{HTML}{FF7F0E}
\definecolor{cgrey}{HTML}{7F7F7F}
\definecolor{cred}{HTML}{D62728}
\definecolor{cpurple}{HTML}{9467BD}
\begin{figure*}[htbp]
\centering
\begin{tikzpicture}[x=1mm,y=6.2mm,
  cqw/.style={line width=0.55pt},
  cw/.style={line width=0.5pt,double distance=1.1pt},
  blk/.style={rounded corners=3pt,inner sep=1.5pt,font=\small,align=center,line width=0.6pt},
  prep/.style={blk,draw=cgreen,fill=cgreen!25},
  basis/.style={blk,draw=cblue,fill=cblue!25},
  coll/.style={blk,draw=cpurple,fill=cpurple!25},
  rot/.style={blk,draw=cred!80!black,fill=cred!35},
  dec/.style={blk,draw=cblue,fill=cblue!25},
  link/.style={line width=1.6pt},
  wl/.style={font=\small,anchor=east},
  pics/cmeter/.style={code={
    \node[blk,draw=cgrey,fill=cgrey!25,minimum width=6mm,minimum height=5.6mm] (-box) {};
    \draw[line width=0.5pt] ([xshift=-2.0mm,yshift=-0.9mm]-box.center) arc[start angle=160,end angle=20,radius=2.1mm];
    \draw[line width=0.5pt,-{Latex[length=1mm]}] ([yshift=-0.9mm]-box.center)--++(55:2.9mm);
  }}]
\foreach \y/\lab in {0/{\ell_1},-1/{\ell_2},-2/u,-3/v}{%
  \draw[cqw] (0,\y)--(112,\y); \node[wl] at (-0.5,\y) {$\lab$};}
\draw[cqw] (0,-4)--(81,-4); \node[wl] at (-0.5,-4) {$f$};
\draw[decorate,decoration={brace,amplitude=2pt,mirror},line width=0.45pt] (-6.2,-1.75)--(-6.2,-3.25);
\node[font=\small,anchor=east,align=right] at (-7.2,-2.5) {Candidate};
\node[prep,minimum width=8mm,minimum height=10.6mm] at (9,-2.5) {$\ket{0,0}$};
\foreach \x/\lab in {23/{V_{\sigma_1}},47/{V_{\sigma_1}^{\dagger}}}{%
  \draw[link,cpurple] (\x,0)--(\x,-2);
  \node[coll,minimum width=9mm,minimum height=4.2mm] at (\x,0) {};
  \node[coll,minimum width=9mm,minimum height=10.6mm] at (\x,-2.5) {$\lab$};}
\node[rot,minimum width=10mm,minimum height=17mm] at (35,-3) {\rotatebox{90}{$R_f(\eta_1\theta_1)$}};
\draw[link,cpurple] (60,-1)--(60,-2);
\node[coll,minimum width=9mm,minimum height=4.2mm] at (60,-1) {};
\node[coll,minimum width=9mm,minimum height=10.6mm] at (60,-2.5) {$V_{\sigma_2}$};
\node[rot,minimum width=10mm,minimum height=17mm] at (72,-3) {\rotatebox{90}{$R_f(\eta_2\theta_2)$}};
\pic at (84,-4) {cmeter};
\draw[link,cblue] (96,-1)--(96,-2);
\node[dec,minimum width=9mm,minimum height=4.2mm] at (96,-1) {};
\node[dec,minimum width=9mm,minimum height=10.6mm] at (96,-2.5) {$V_{\sigma_2}^{\dagger}$};
\node[dec,minimum width=7mm,minimum height=10.6mm] at (106,-2.5) {$D^{\dagger}$};
\draw[cw] (87.2,-4)--(101,-4)--(101,-3.38);
\node[font=\small,anchor=north] at (101,-4.1) {$b=1$};
\draw[dashed,cblue,line width=0.5pt,rounded corners=3pt] (90.5,-0.55) rectangle (110.5,-3.5);
\draw[decorate,decoration={brace,amplitude=3pt},line width=0.45pt] (17.5,0.5)--(52.5,0.5) node[midway,above=2pt,font=\small] {Block $E_1$};
\draw[decorate,decoration={brace,amplitude=3pt},line width=0.45pt] (54.5,0.5)--(78,0.5) node[midway,above=2pt,font=\small] {Block $E_2$};
\draw[decorate,decoration={brace,amplitude=3pt},line width=0.45pt] (90.5,0.5)--(110.5,0.5) node[midway,above=2pt,font=\small] {Decoder};
\end{tikzpicture}
\caption{\textbf{Circuit realisation of one emission attempt with two radiating colour lines.} The wires $\ell_1$ and $\ell_2$ are the qutrits of the radiating lines, $u$ and $v$ those of the colour and anticolour lines of the candidate gluon, and $f$ is the flag qubit. The candidate is prepared empty, as $\ket{0,0}$ in the label basis (green). Each radiating line $\ell_j$ contributes one block $E_j$. First, $V_{\sigma_j}$ (purple) maps the three states in which the line has emitted a gluon onto the single candidate label $\ket{1,0}$ and leaves $\ket{0,0}$ unchanged; $\sigma_j$ is $\mathbf 3$ for a colour line and $\bar{\mathbf 3}$ for an anticolour line. The rotation $R_f$ (red) is Eq.~\eqref{eq:rotation} in this basis: it acts on the candidate and the flag, and rotates between $\ket{0,0}$ with flag 0 (no emission from this line) and $\ket{1,0}$ with flag 1 (emission from this line). Its angle, the only part of the circuit that depends on the momenta, is $\eta_j\theta_j$, with $\theta_j$ given by Eq.~\eqref{eq:angle} and $\eta_j=+1$ for a colour line and $-1$ for an anticolour line. Finally, $V_{\sigma_j}^\dagger$ reverses the change of basis. After the last rotation, the flag is measured (grey). If $b=1$, a gluon has been emitted, and the decoder (blue) completes the last block with $V_{\sigma_2}^\dagger$ and returns the new gluon from the label basis to the colour basis with $D^\dagger$. If $b=0$, the decoder is omitted.}
\label{fig:circuit}
\end{figure*}